%% file: main.tex
\documentclass[10pt, conference]{IEEEtran}

 \IEEEoverridecommandlockouts
\usepackage{cite}
\usepackage{amsmath,amssymb,amsfonts}
\usepackage{algorithmic}
\usepackage{graphicx}
\usepackage{textcomp}
\usepackage{listings}
\usepackage{diagbox}
\usepackage{url}
\usepackage{multirow}
\usepackage{multicol}
\usepackage{balance}
\usepackage{color}
\usepackage{tabularray}
\usepackage{subcaption}
\usepackage{enumerate}
\usepackage{enumitem}
\usepackage{xcolor}
\usepackage{soul}
\def\BibTeX{{\rm B\kern-.05em{\sc i\kern-.025em b}\kern-.08em
    T\kern-.1667em\lower.7ex\hbox{E}\kern-.125emX}}
\usepackage{algorithmic}
\usepackage[font=scriptsize]{caption}
\usepackage[linesnumbered,ruled,vlined]{algorithm2e}
\usepackage{array}
\usepackage{float}
\usepackage{comment}
\usepackage{colortbl}
\usepackage{etoolbox}

\newbool{ANTS}
\booltrue{ANTS}
\usepackage{orcidlink}
\hypersetup{hidelinks}
\title{Optimizing Compression of OS Images}

\author{
\IEEEauthorblockN{Pinki Pinki\,\orcidlink{0000-0001-8388-4216}}
\IEEEauthorblockA{BITS Pilani Goa, India\\
456pinkiyadav@gmail.com}
\and
\IEEEauthorblockN{Prathamesh Dubey}
\IEEEauthorblockA{BITS Pilani Goa, India\\
h20230063@goa.bits-pilani.ac.in}
\and
\IEEEauthorblockN{Raja Reddy}
\IEEEauthorblockA{BITS Pilani Goa, India\\
h20230055@goa.bits-pilani.ac.in}
\and
\IEEEauthorblockN{Arnab Kumar Paul}
\IEEEauthorblockA{BITS Pilani Goa, India\\
arnabp@goa.bits-pilani.ac.in}
\and
\IEEEauthorblockN{Vinayak Naik\,\orcidlink{0000-0003-3637-2167}}
\IEEEauthorblockA{BITS Pilani Goa, India\\
vinayak@goa.bits-pilani.ac.in}
}

\begin{document}
\maketitle
\input{abstract}

\input{introduction}
\input{background}
\input{problem}
\input{Implementation}

\input{evaluation}
\input{conclusion}

\section*{Acknowledgment}
We thank Dhruva Inc for its support of this research. Its funding and resources made the data collection and analysis possible, and its guidance helped us carry the work through to completion.

%    \balance
% \bibliographystyle{ACM-Reference-Format}
% \bibliography{refs}
\bibliographystyle{unsrt}
\bibliography{refs}

\end{document}

%% file: abstract.tex
\label{sec:abstract}
\maketitle

\begin{abstract}
We host virtual machines (VMs) that run operating systems in the cloud. Backing up VMs in the cloud is resource intensive.
We can break up the Operating System (OS) into chunks and compress them individually. The other parameter is the compression level of the compression algorithm. The question of selecting the size of the chunks and the compression level in the context of compression of the operating system is novel.

We evaluate data compression techniques across operating systems of three sizes, by comparing the effect of chunk size and compression level, both with and without user data. The chunk size is the unit of data that is compressed at a time by the compression algorithm. The evaluation metrics are the time taken, compression ratio, CPU utilization, and memory usage for varying chunk sizes and compression levels. Our findings highlight the importance of balancing these factors based on system constraints and application priorities.
%smaller chunks (1MB) at higher compression levels offer the best compression ratios, but at the expense of longer processing times. In contrast, larger chunks (32MB or a single chunk of the entire OS) provide faster compression speeds but yield lower compression efficiency. %The presence of user data significantly affects memory and processing time, making larger chunks preferable to reduce overhead. 
% The study suggests that for optimal performance, a balance must be struck between chunk size, compression ratio, and time, depending on system resources and application requirements.%\textcolor{red}{It suggests that the compression level of ten using the Zstandard compression tool strikes an optimal balance between efficiency and resource expenditure.} %The paper concludes that careful selection of chunk size and compression level is crucial for optimizing performance.
We find that a 16MB chunk size combined with compression levels 10–15 offers the most balanced performance in all metrics. When compression speed and ratio are prioritized, we have to expend a lot more CPU and memory.
%However, they incur significantly higher CPU and memory usage.
The presence of user data further improves the compression ratio, but leads to increased computational overhead, particularly for large operating systems with smaller chunk sizes. %Overall, 16MB with compression level 10 using the Zstandard compression tool emerges as an optimal choice for general-purpose applications, balancing efficiency and resource expenditure.
\end{abstract}

%% file: introduction.tex
\section{Introduction}
\label{sec:intro}
In the modern world, the proliferation of data is exponential. According to the International Data Corporation, worldwide data is predicted to reach 180 zettabytes by 2025, which is a great increase from just 35 zettabytes of data in 2018. There are many factors that have contributed to this rapid growth, such as IoT devices, social media, and other digital platforms. As a result, data compression has become a very important step in handling this exponential growth of data.

Data compression allows for efficient storage of large volumes of data, which is important for businesses, researchers, and individuals who handle large datasets. By reducing the amount of data, compression enables data sharing on networks, thereby reducing network bandwidth usage and benefiting consumers and service providers. In the field of multimedia, compression allows images, videos, and audio to maintain their quality while reducing their size, making them easy to share and play without sacrificing too much fidelity. 
Data compression is a significant tool in the optimization of digital information storage, transmission, and processing, making it an indispensable tool in the today interconnected world. However, its performance can vary significantly given the type of data. This paper aims to investigate and enhance the performance of compressing different operating systems to provide comprehensive analysis and optimization strategies to address the challenges while backing up images of operating systems.By understanding the performance of the compression algorithm on different operating systems, we can develop more efficient and effective methods to manage the ever-increasing volumes of data.

The OS compression is the compression of the OS image, which can include only the OS or both the OS and user data. This practice helps to reduce storage requirements and accelerate the recovery and recovery process, which is crucial for efficient data protection strategies and to reduce downtime in case of system failures or data loss. It also saves system resources such as CPU and disk space, especially in virtualized or cloud environments where we need to be extremely aggressive in optimizing resource consumption. Compression can alleviate resource contention and improve overall system performance by reducing the amount of data that must be processed and stored. 

This paper examines the improvement of data compression performance within operating systems of different sizes. It also investigates the efficiency of the popular compression technique and analyzes its impact on time and storage. Knowing the impact, our objective is to provide recommendations on how to optimize data compression in computing environments with different operating systems.

%% file: background.tex
\section{Background}
\label{sec:background}
% \subsection{Background}

We explore the fundamental concepts of data compression and the Zstandard algorithm for fast compression that significantly reduces data size. %As digital data continues to grow exponentially, there has been an increasing need to find efficient and effective means of digital storage, transmission, and processing of large volumes of data.  
%\subsection{Data Compression}
Data compression ~\cite{wolfram2022, geeksforgeeks2022} is critical for modern computing and telecommunications. With the exponential growth of digital data, there has been a growing demand for efficient and effective ways to store, transmit, and process large amounts of information. 
Data compression addresses this need by reducing the size of data, making it easier to manage, store, and transmit. 
Data compression algorithms fall into two main categories, lossless and lossy. Each category has different characteristics and usage that is suitable for different scenarios.
Lossless compression preserves all original data, making it ideal for text and critical files. 

Common methods include LZ77, LZ78, DEFLATE (used in ZIP and PNG), BZIP2 (uses Burrows-Wheeler Transform (BWT)), XZ (LZMA/LZMA2), and Zstandard, which is fast and efficient for real-time use. Lossy compression reduces the size of the file by discarding less essential data suitable for media files. Prominent lossy compression algorithms include MP3 and AAC for audio, JPEG for images, and MPEG standards such as H.264 for video. Hybrid compression combines both types, as seen in JPEG2000 and H.264/AVC (Advanced Video Coding), preserving quality where needed while achieving better compression elsewhere. For OS compression, we have to use lossless compression.

\subsection{Zstandard Compression Algorithm}
\begin{figure}[h]
    \centering
    \includegraphics[width=0.45\textwidth]{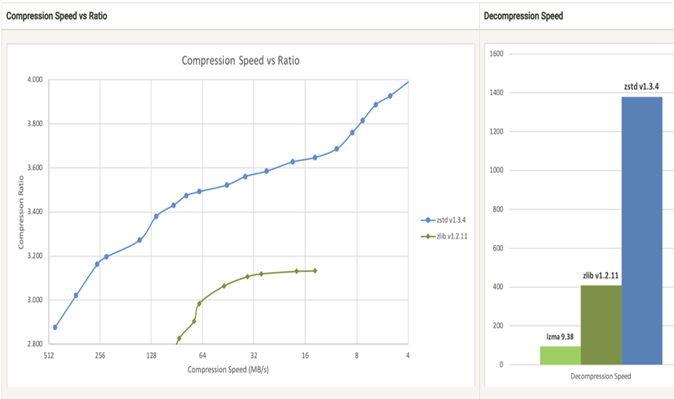}
    \caption{Performance comparison of Zstandard (v1.3.4) with zlib (v1.2.11) and lzma (9.38) on a server running Linux Debian with a Core i7-6700K CPU @ 4.0GHz. The left panel illustrates the trade-off between compression speed (MB/s) and compression ratio, while the right panel shows the decompression speed for each algorithm.}
    \label{fig:CompressionVsSpeed}
\end{figure}

Zstandard is a lossless data compression algorithm developed by Yann Collet from Facebook. \textit{zstd}~\cite{collet2016zstandard} is the corresponding reference implementation in C, released as open-source software on 31 August 2016. 
\textit{zstd} can trade compression speed for stronger compression ratios. It is configurable by small increments. The decompression speed is preserved and remains roughly the same in all settings, a property shared by most \textit{LZ} compression algorithms, such as \textit{zlib} and \textit{lzma}, refer to Table~\ref{fig:zstd} refer to Figure~\ref{fig:CompressionVsSpeed}.
We chose \textit{zstd} because of its widespread industrial adoption, high performance, and flexibility. It is widely used in modern systems and applications such as Facebook’s infrastructure, Linux kernel, PostgreSQL, and various cloud backup services, proving its robustness and reliability in real-world environments.

\begin{table}[ht]
\centering
\begin{tabular}{|l|c|c|c|}
\hline
\textbf{Compressor Tool} & \textbf{Compression} & \textbf{Compression} & \textbf{Decompression} \\
 & \textbf{Ratio} & \textbf{Rate} (MBps) & \textbf{Rate} (MBps) \\
\hline
\textit{zstd} 1.5.6 -1 & 2.887 & 510  & 1580  \\
\hline

\textit{zlib} 1.2.11 -1 & 2.743 & 95  & 400  \\
\hline
\textit{brotli} 1.0.9 -0 & 2.702 & 395  & 430  \\
\hline
\textit{zstd} 1.5.6 --fast=1 & 2.437 & 545  & 1890  \\
\hline
\textit{zstd} 1.5.6 --fast=3 & 2.239 & 650  & 2000  \\
\hline
\textit{quicklz} 1.5.0 -1 & 2.238 & 525  & 750  \\
\hline
\textit{lzo1x} 2.10 -1 & 2.106 & 650  & 825  \\
\hline
\textit{lz4} 1.9.4 & 2.101 & 700  & 4000  \\
\hline
\textit{lzf} 3.6 -1 & 2.077 & 420  & 830  \\
\hline
\textit{snappy} 1.1.9 & 2.073 & 530  & 1660  \\
\hline
\end{tabular}
\vspace{0.7em} 
\caption{Performance comparison of \textit{zstd} with other compression algorithms on a desktop system equipped with a Core i7-9700K CPU @ 4.9GHz and running Ubuntu 20.04. This table illustrates \textit{zstd} compression efficiency and rate relative to other algorithms.}
\label{fig:zstd}
\end{table}

\subsection{OS Compression}
OS compression involves reducing the size of an operating system image, which may contain only the OS or both the OS and user data. This process optimizes storage by minimizing backup sizes, reducing storage requirements, accelerating backup-recovery times, and minimizing downtime in the event of system failures or data loss. In virtualized or cloud environments, where multiple virtual machines share resources, compression helps alleviate resource contention by lowering CPU and disk space usage, improving overall system performance. OS compression can enhance security through encryption, and confidential information can be kept safe against unauthorized access during storage or transmission. It also benefits low-bandwidth environments by enabling faster deployments and updates, making it useful for remote systems, edge computing, and IoT devices. Compression lowers infrastructure costs by reducing storage and bandwidth demands, including cloud storage, backup, and data transfer expenses.OS compression in IT management enhances efficiency, security, and cost-effectiveness while ensuring seamless system operations.

\section{Related Work}
Evaluating data compression performance across heterogeneous platforms involves multiple metrics. These are compression ratio, processing time, memory and CPU utilization. Recent research has proved that compression efficiency is file-specific and certain formats can achieve significant reductions but others can be minimally affected ~\cite{Yang2023CompressionPA}. Maulana \textit{et al.}~\cite{maulana2023efficiency} proved that the compression performance depends on the type of file as well as the operating system. In the comparative analysis of tools, including WINRAR and 7-Zip, on Windows 11 and Ubuntu 23.10, they have found that the complexity of files and the system environment greatly influence the compression results. Promberger \textit{et al.}~\cite{promberger2023characterization} found that the CPU platform (ARM, IBM, or Intel) does not significantly influence algorithm performance, but accelerators can improve throughput and reduce CPU usage.

The choice of the algorithm is also a key factor in performance optimization. Widely used algorithms, such as Huffman coding, Lempel-Ziv-Welch (LZW), and Deflate, have been extensively studied for text compression in terms of space savings and processing efficiency~\cite{P2023TheSO}. Augeri \textit{et al.}~\cite{augeri2007analysis} proposed a combined efficiency metric integrating compression ratio and execution speed, concluding that general-purpose compressors often outperform XML-specific ones. For specialized applications, such as data compression by Synthetic Aperture Radar (SAR), Pieterse \textit{et al.}~\cite{pieterse2019metrics} emphasized the need for standardized metrics in both the data and the image domains, considering the trade-off between data reduction and degradation. These studies highlight the importance of considering multiple factors when evaluating compression performance across diverse platforms and data types. However, there have been no studies on OS-based compression methods that deal with a large number of heterogeneous files.

The compression of large files has been studied primarily for text~\cite{mahoney2011large} and log files~\cite{yao2020study}. Studies show that maximum compression is achieved at the cost of speed and memory. Such an analysis depends on the data's repetitive nature, which does not hold for operating system-based files, which contain a heterogeneous set of large files. Agarwal \textit{et al.}~\cite{agarwal2004approximation} propose differential compression for very large files, which works well when the differences between two versions of the files are not substantial. However, this approach will not work for VM-based OS compression, where the backups are done of VMs once substantial updates have been made. A semistatic phrase-based approach has also been applied for general-purpose large data~\cite{cannane2002general}, where a training phase is used. However, this approach does not provide the best performance for cost-effective, real-time VM backups, where speed is important for OS compression along with compression ratio.
OS compression has been studied only in the context of VM management. Smith \textit{et al.}~\cite{smith2008izo} develop IZO, a large window compression tool specifically for VM images.The current state-of-the-art compression library, \textit{zstd} has a configurable parameter called window size, which can be varied by varying the compression levels. The concept of window size is similar to that in IZO. Therefore, the performance of \textit{zstd} needs to be analyzed for OS compression. Bandwidth-aware compression techniques~\cite{li2017bac, hou2013tradeoffs} are also used for VM management. However, this is not relevant for archival purposes of the VM, as in this study, as this is used primarily for live VM migration, where specific VM components are compressed at a time.

%% file: problem.tex
\section{Problem Statement, Evaluation Metrics, and Experimental Setup}
\label{sec: problem statement}
Efficient data compression is critical to speed up computation, optimize storage, and reduce transmission costs. For compression, we can choose the size of the data chunks to be compressed at a time and the compression level. The larger the chunk, the greater the opportunity to compress the data. This is due to increased redundancy in the data. However, execution may take more time, CPU, and memory. Similarly, the higher the compression ratio, the greater the opportunity to compress the data. Again, it may take more time, CPU, and memory to execute.

\subsection{Problem Statement}
The goal is to find the optimal combination of the data chunk size and compression level, which minimizes the compression time, CPU utilization, and memory usage while maximizing the compression ratio, considering a set of operating systems with varying sizes with and without data. The problem lies in finding the optimal trade-off between these factors in order to improve performance across different environments.

\begin{comment}
Mathematically, the objective can be formulated as follows:
\begin{equation*}
\underset{C, S}{\arg\min} \quad T(C, S), M(C, S), U(C, S) 
\\
\quad \text{while max} \quad R(C, S)
\end{equation*}
where:
\begin{itemize}
    \item \(C\) represents the compression level.
    \item \(S\) denotes the chunk size.
    \item \(T(C, S)\) is the compression time for a given compression level and chunk size.
    \item \(M(C, S)\) represents the memory usage.
    \item \(U(C, S)\) denotes the CPU utilization.
    \item \(R(C, S)\) is the compression ratio.
\end{itemize}

The objective is to analyze the trade-offs and derive insights into the best configuration for different operating system environments.
\end{comment}

\subsection{Evaluation Metrics}
We measure the following metrics to assess the efficiency of different chunk sizes and compression levels.

\noindent \textbf{Compression Time} It is the time to compress the data. If \( t_{\text{start}} \) is the time at which compression starts and \( t_{\text{end}} \) is the time at which compression ends, it can be expressed as follows.
\[
\text{Compression Time} = t_{\text{end}} - t_{\text{start}}
\]
\noindent \textbf{Compression Ratio} It is determined by dividing the original data size by the compressed data size. Mathematically, it is expressed as follows.
\[ 
\text{Compression Ratio} = \frac{\text{Original Data Size}}{\text{Compressed Data Size}}
\]
\noindent \textbf{CPU Utilization}  
It is the percentage of processor resources consumed during compression.
\begin{equation}
\text{CPU Utilization} = \frac{\text{Total CPU Time Used}}{\text{Elapsed Time}} \times 100\%
\end{equation}
\noindent \textbf{Memory Usage}  
It is the amount of RAM consumed during the compression process. It is influenced by chunk size and compression level. If \( M_{\text{initial}} \) is the memory before compression and \( M_{\text{final}} \) is the peak memory used, it is calculated as follows.
\begin{equation}
\text{Memory Usage} = M_{\text{final}} - M_{\text{initial}}
\end{equation}
Ideally, we want less compression time, a high compression ratio, less CPU usage, and less memory utilization.

%% file: Implementation.tex
%\section{Implementation}
%\label{sec:implement}
\subsection{Experimental Setup}
We utilize Python scripts with the \textit{zstd} library for compression and \textit{psutil} library for system monitoring and management. 
We use a VM image of the operating system for the compression. This scenario also covers the OS running in the cloud. We use Virtual Machine Disk (VMDK) files, which are containers that hold virtual machines and snapshots of the operating system, and can be deployed in virtualized environments. We divide the VMDK files into multiple chunks of varying sizes. We use five chunk sizes 1MB, 8MB, 16MB, 32MB, and a whole chunk containing the entire OS.

We use operating systems of three sizes-- Ubuntu of 6.9GB as a large OS, CentOS of 4.6GB as a medium OS, and Damn Small Linux (DSL) of 2.3GB as a small OS.
We evaluate each OS with and without 800MB of user data. These experiments give us insights into the trade-offs between data chunk size, compression level, size of OS, and presence of user data in terms of compression time, compression ratio, CPU utilization, and memory utilization.

%% file: evaluation.tex
\label{sec:eval}

\section{Measurements Without User data}
We present experimental measurements across three operating systems of different sizes, without user data. We examine how chunk size and compression levels affect computation time, compression ratio, CPU utilization, and memory utilization.

\subsection{Large OS of Size 6.9GB}
    \subsubsection{Compression Time} 
The compression time decreases significantly with increasing chunk size. The 1MB chunk takes the longest time (ranging from $\sim$72.68 minutes to $\sim$121.70 minutes) depending on the compression level, as shown in Figure~\ref{ubuntuwtct}. The compression time for larger chunks such as 32MB and the whole chunk is drastically reduced to $\sim$3.95 minutes and $\sim$1.60 minutes, respectively.

\begin{comment}As the compression level increases from 1 to 22, the time required also increases mostly for smaller chunks, where a steep increase is observed beyond level 15, as shown in Figure~\ref{ubuntuwtct}. Larger chunks exhibit a more gradual increase.
\end{comment}
The trend shown in Figure~\ref{ubuntuwtct} indicates that higher compression levels yield a better compression ratio, but at the cost of additional computational overhead, especially for small chunk sizes.
        
    \subsubsection{Compression Ratio} 
As the compression level increases, the compression ratio improves for all chunk sizes. As seen in Figure~\ref{ubuntuwtcr} beyond level 15, there is a significant increase in the compression ratio for larger chunks, especially for larger chunk sizes. The 1MB chunk size exhibits the lowest compression ratio ($\sim$1.96{\%}) at higher levels, while the 8MB, 16MB, and 32MB chunk sizes achieve compression ratios of $\sim$2.02{\%} to 2.08{\%} at higher levels. The whole chunk attains the highest compression ratio ($\sim$2.21{\%}) at Level 22.

    \subsubsection{CPU Utilization} 
    The 1MB chunk size has the lowest CPU utilization ranging from $\sim$0.45\% to $\sim$4.95\%. The CPU usage for 8MB, 16MB, and 32MB chunks are 0.82\%, 1.28\%, and 1.78\%, respectively. The whole chunk has the highest CPU utilization (3.9\%), indicating a higher computational load as shown in Figure~\ref{ubuntuwtcpu}.

    \subsubsection{Memory Utilization} 
\begin{figure}[h!]
\centering

% First Row
\begin{subfigure}{0.24\textwidth}
    \includegraphics[width=\textwidth]{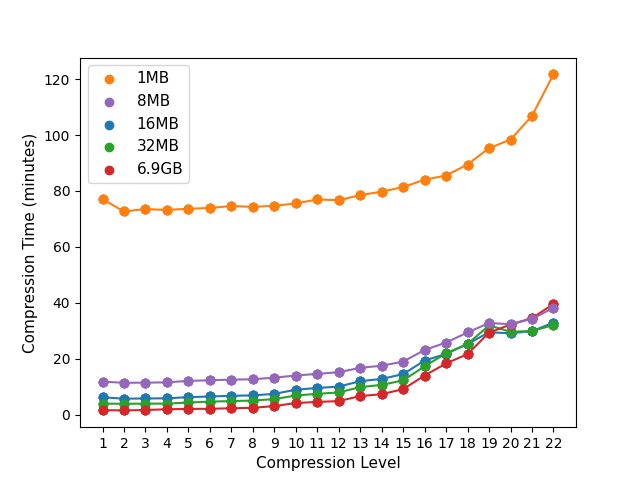}
    \subcaption{Compression Level for variation in Compression Time}
    \label{ubuntuwtct}
\end{subfigure}
\hfill
\begin{subfigure}{0.24\textwidth}
    \includegraphics[width=\textwidth]{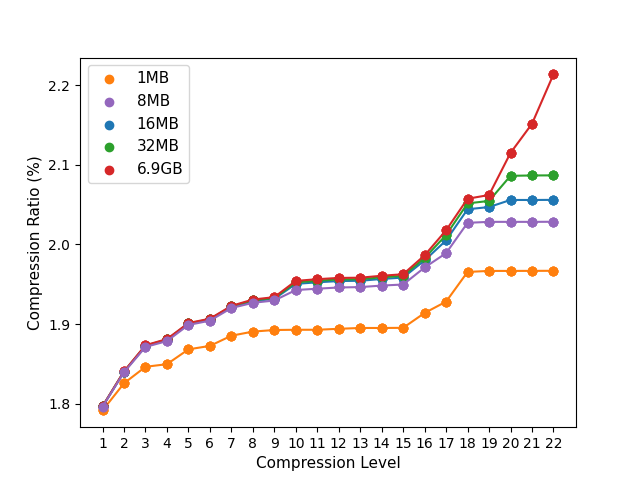}
    \subcaption{Compression Level for variation in Compression Ratio}
    \label{ubuntuwtcr}
\end{subfigure}

% \vspace{0.25cm}

% Second Row
\begin{subfigure}{0.24\textwidth}
    \includegraphics[width=\textwidth]{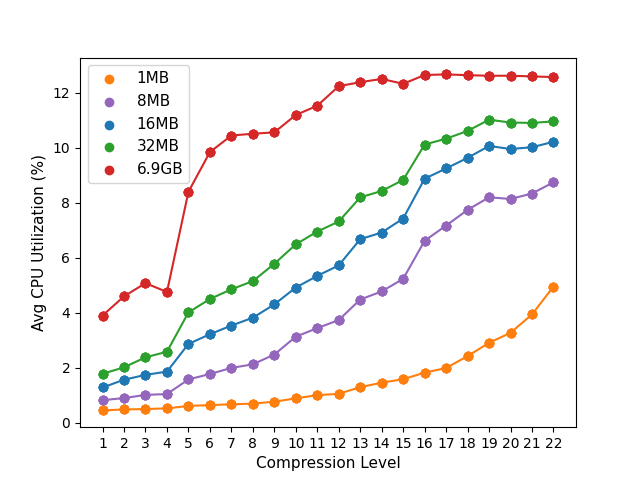}
    \subcaption{Compression Level for variation in avg CPU Utilization}
    \label{ubuntuwtcpu}
\end{subfigure}
\hfill
\begin{subfigure}{0.24\textwidth}
    \includegraphics[width=\textwidth]{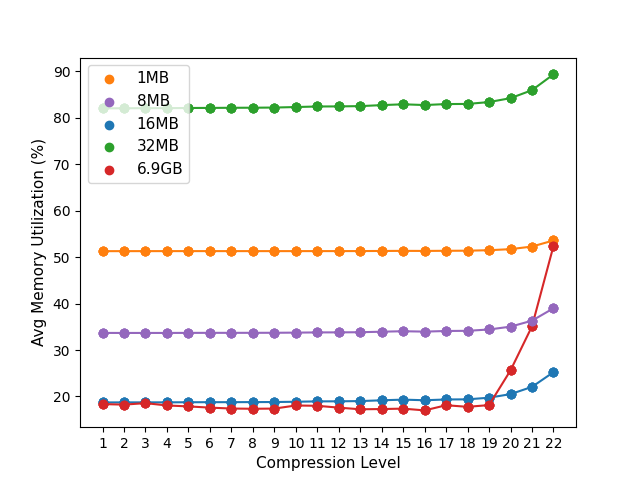}
    \subcaption{Compression Level for variation in avg Memory Utilization}
    \label{ubuntuwtmemory}
\end{subfigure}

\caption{Compression Time, Compression Ratio, average CPU Utilization, and average Memory Utilization for variation in Compression Level for a large OS without user data.}
\label{eval:UbuntuWT}
\end{figure}

    The 1MB chunk size exhibits an average memory utilization of $\sim$51.27\% to $\sim$53.58\%. 8MB and 16MB chunk sizes show moderate usage ($\sim$33.67\% and $\sim$18.71\%, respectively). 32MB chunk has a higher memory usage of $\sim$89.33\%. The whole chunk utilizes $\sim$18.36\%, benefiting from efficient memory handling for large data blocks, as shown in Figure~\ref{ubuntuwtmemory}.

\begin{figure}[h!]
\centering

% First Row
\begin{subfigure}{0.24\textwidth}
    \includegraphics[width=\textwidth]{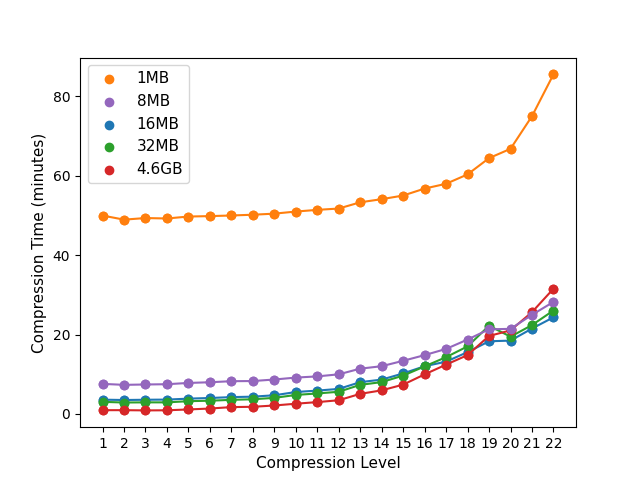}
    \subcaption{Compression Level for variation in Compression Time}
    \label{centwtct}
\end{subfigure}
\hfill
\begin{subfigure}{0.24\textwidth}
    \includegraphics[width=\textwidth]{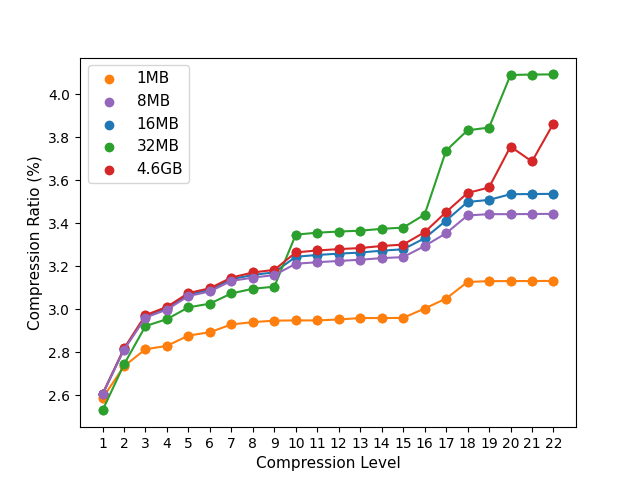}
    \subcaption{Compression Level for variation in Compression Ratio}
    \label{centwtcr}
\end{subfigure}

% \vspace{0.25cm}

% Second Row
\begin{subfigure}{0.24\textwidth}
    \includegraphics[width=\textwidth]{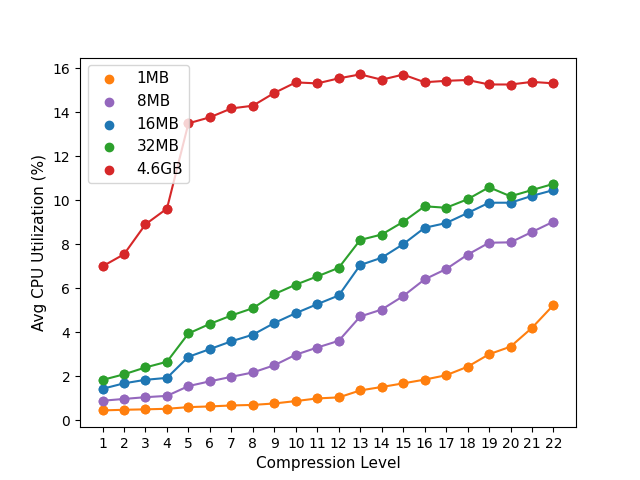}
    \subcaption{Compression Level for variation in avg CPU Utilization}
    \label{centwtcpu}
\end{subfigure}
\hfill
\begin{subfigure}{0.24\textwidth}
    \includegraphics[width=\textwidth]{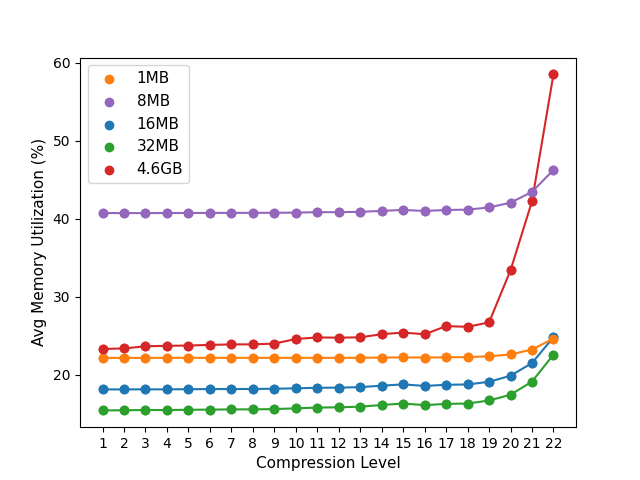}
    \subcaption{Compression Level for variation in avg Memory Utilization}
    \label{centwtmemory}
\end{subfigure}

\caption{Compression Time, Compression Ratio, average CPU Utilization, and average Memory Utilization for variation in Compression Level for a medium OS without user data.}
\label{eval:CentWT}
\end{figure}

\begin{figure}[h!]
\centering

% First Row
\begin{subfigure}{0.24\textwidth}
    \includegraphics[width=\textwidth]{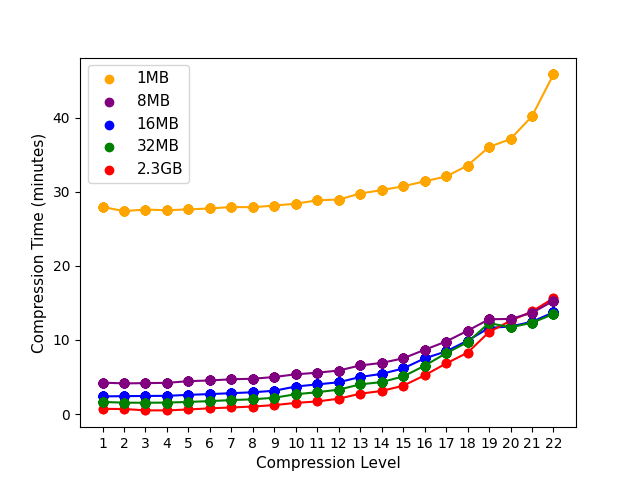}
    \subcaption{Compression Level for variation in Compression Time}
    \label{dslwtct}
\end{subfigure}
\hfill
\begin{subfigure}{0.24\textwidth}
    \includegraphics[width=\textwidth]{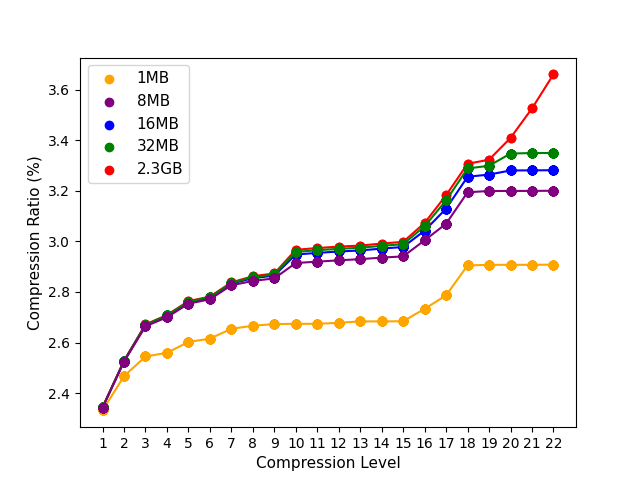}
    \subcaption{Compression Level for variation in Compression Ratio}
    \label{dslwtcr}
\end{subfigure}

% \vspace{0.25cm}

% Second Row
\begin{subfigure}{0.24\textwidth}
    \includegraphics[width=\textwidth]{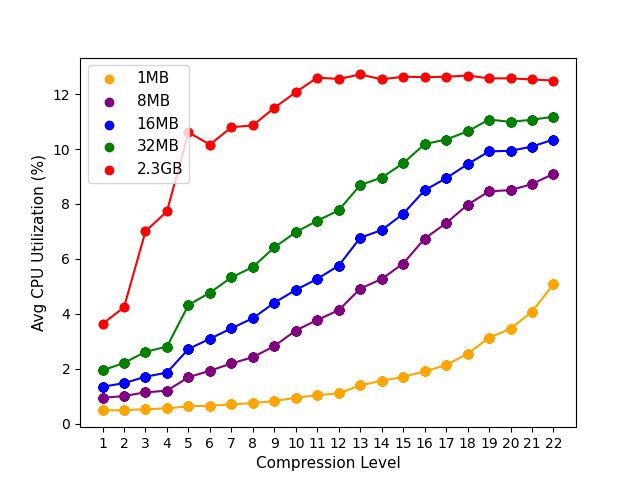}
    \subcaption{Compression Level for variation in avg CPU Utilization}
    \label{dslwtcpu}
\end{subfigure}
\hfill
\begin{subfigure}{0.24\textwidth}
    \includegraphics[width=\textwidth]{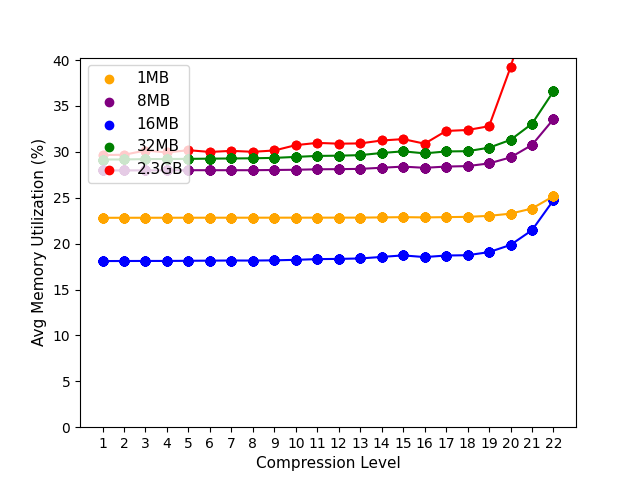}
    \subcaption{Compression Level for variation in avg Memory Utilization}
    \label{dslwtmemory}
\end{subfigure}

\caption{Compression Time, Compression Ratio, average CPU Utilization, and average Memory Utilization for variation in Compression Level for a small OS without user data.}
\label{eval:DSLWT}
\end{figure}

\subsection{Medium OS of Size 4.6GB} 
    \subsubsection{Compression Time} 
The 1MB chunk size takes the longest time (ranging from $\sim$49.9 to $\sim$85.47 minutes), depending on the compression level, as shown in Figure~\ref{centwtct}.
\begin{comment}
where the orange line is significantly higher than the others.
\end{comment} 
Larger chunks, such as 32MB and the whole chunk, reduce the compression time to $\sim$3.05 minutes and $\sim$0.95 minutes, respectively. This trend indicates that larger chunks significantly reduce compression time due to improved processing efficiency.
As compression levels increase, the time required also increases, especially for smaller chunks, where the jump becomes sharp after level 15. Larger chunks exhibit a more gradual increase, as shown in Figure~\ref{centwtct}. This suggests that while higher compression levels improve compression ratios, they significantly increase processing time for smaller chunks.
            
        \subsubsection{Compression Ratio}  
        As the compression level increases, the compression ratio improves for all chunk sizes. Beyond Level 15, there is a sharper increase in the compression ratio, particularly for larger chunk sizes, as shown in Figure~\ref{centwtcr}. 1MB chunk size has the lowest compression ratio ($\sim$2.58{\%}), while 8MB, 16MB, and 32MB chunk sizes achieve compression ratios of $\sim$2.6{\%} to 4.1{\%} at higher levels, while the whole chunk size achieves the highest compression ratio ($\sim$2.6{\%} to $\sim$3.86{\%} at Level 22). 

       \subsubsection{CPU Utilization} 
        The 1MB chunk size has the lowest CPU utilization ($\sim$0.4-5.2\%). The 8MB, 16MB, and 32MB chunks gradually increase CPU utilization ($\sim$0.88\% at lower levels to $\sim$10.73\% at higher levels). The whole chunk shows the highest CPU utilization ($\sim$15.71\%), indicating a high computational load. 
        The larger chunk sizes exhibit an upward trend in CPU utilization as compression levels increase, as shown in Figure~\ref{centwtcpu}.   
        \subsubsection{Memory Utilization} 
        The 1MB chunk size exhibits the highest memory utilization ($\sim$22\%), likely due to frequent memory allocations. The 8MB and 16MB chunk sizes show slightly higher memory usage ($\sim$40.7\% -$\sim$18\%). The 32MB chunk size has significantly lower memory usage ($\sim$15.45\%). The whole chunk size utilizes around $\sim$23.32\% memory at lower levels but rises sharply to $\sim$58.5\% at higher levels (Level 22), indicating increased memory demands with higher compression levels, as shown in Figure~\ref{centwtmemory}.

\subsection{Small OS of Size 2.3GB}
\subsubsection{Compression Time} 
The 1MB chunk size takes the longest time (ranging from $\sim$27.95 to $\sim$45.85 minutes), depending on the compression level, as shown in Figure~\ref{dslwtct}, where the orange line is significantly higher than the others. Larger chunks, such as 32MB and whole chunk, reduce the compression time to $\sim$1.63 minutes and $\sim$0.69 minutes, respectively. This trend indicates that larger chunks significantly reduce compression time due to improved processing efficiency.
As the compression levels increase, the time required also increases, especially for smaller chunks, where the jump becomes sharp after level 15. Larger chunks exhibit a more gradual increase, as shown in Figure~\ref{dslwtct}. This suggests that while higher compression levels improve compression ratios, they introduce additional computational overhead, especially for smaller chunks.
    \subsubsection{Compression Ratio} 
    As the compression level increases, the compression ratio improves for all chunk sizes. Beyond Level 15, there is a sharper increase in the compression ratio, particularly for larger chunk sizes, as shown in Figure~\ref{dslwtcr}. The 1MB chunk size has the lowest compression ratio ($\sim$2.33{\%}) at higher levels. The 8MB, 16MB, and 32MB chunk sizes achieve compression ratios of $\sim$2.34{\%} to 2.76{\%} at higher levels, while the whole chunk size achieves the highest compression ratio ($\sim$3.66{\%} at Level 22).
    \subsubsection{CPU Utilization} The 1MB chunk size has the lowest CPU utilization (0.47\%). 8MB, 16MB, and 32MB chunks exhibit increased CPU usage (0.93\%, 1.34\%, and 1.93\%, respectively). The whole chunk has the highest CPU utilization (3.62\%), indicating a higher computational load, as shown in Figure~\ref{dslwtcpu}.
    \subsubsection{Memory Utilization} 
    The 1MB chunk size exhibits an average memory utilization of 22.81\%. The 8MB and 16MB chunk sizes show moderate usage (27.97\% and 18.10\%, respectively). The 32MB chunk has a higher memory usage of 29.16\%. The whole chunk utilizes 29.65\%, benefiting from efficient memory handling for large data blocks, as shown in Figure~\ref{dslwtmemory}.

\section{Measurements With User data}
We present experimental measurements in three operating system sizes with user data. 
\subsection{Large OS of Size 6.9GB}
\subsubsection{Compression Time} 

The 1MB chunk size takes the longest time $\sim$84.86 minutes at Level 1, increasing considerably to 139.38 minutes at Level 22 for compression, as shown in Figure~\ref{ubuntuwct}, where the orange line is significantly higher than the others. Larger chunks, such as 32MB and the whole chunk, reduce the compression time to $\sim$4.36 minutes and $\sim$1.76 minutes, respectively. This indicates that compression time reduces significantly as the chunk size increases due to improved processing efficiency. Larger chunks allow better resource utilization, reducing overhead and increasing processing speed.
As the compression level increases from 1 to 22, the time required generally increases, especially for smaller chunk sizes, as shown in Figure~\ref{ubuntuwct}. For 1MB chunks, the time increases drastically with higher compression levels, especially beyond Level 15 (i.e., from $\sim$91.09 minutes at Level 15 to $\sim$139.38 minutes at Level 22).
Larger chunks exhibit a more gradual increase (e.g., 32MB takes $\sim$4.36 minutes at Level 1 to $\sim$33.60 minutes at Level 22, and for whole chunk, $\sim$1.76 minutes at Level 1 to $\sim$41.78 minutes at Level 22).This suggests that higher compression levels improve compression ratios but significantly increase execution time, particularly for smaller chunk sizes.

    \subsubsection{Compression Ratio} %Figure~\ref{ubuntuwcr} presents the compression ratio across different chunk sizes. 
    The compression ratio improves across all chunk sizes as the compression level increases, as shown in Figure~\ref{ubuntuwcr}. For smaller chunks, such as the 1MB chunk size, the ratio slightly improves from $\sim$1.93\% at Level 1 to $\sim$2.13\% at Level 22. In contrast, larger chunk sizes, such as 32MB, exhibit a more significant increase, with the ratio improving from $\sim$1.94\% at Level 1 to $\sim$2.50\% at Level 22. The highest compression ratio is observed with the whole chunk size, where the ratio increases from $\sim$1.94\% at Level 1 to $\sim$2.71\% at Level 22. The results indicate that larger chunk sizes benefit more from higher compression levels, achieving better compression efficiency.    
    \subsubsection{CPU Utilization} CPU usage increases with compression level across all chunk sizes. The 1MB chunk size exhibits the lowest CPU utilization ($\sim$0.38–4.97\%), maintaining a relatively steady profile. The 8MB, 16MB, and 32MB chunk sizes show a gradual increase in CPU usage ($\sim$0.82–10.60\%) as compression levels increase. The whole chunk size experiences the highest CPU utilization, starting at $\sim$3.96\% and reaching a peak at $\sim$12.58\% at Level 22, indicating a significantly higher computational load at larger chunk sizes, as shown in Figure~\ref{ubuntuwcpu}.
    \subsubsection{Memory Utilization} 
\begin{figure}[h!]
\centering

% First Row
\begin{subfigure}{0.24\textwidth}
    \includegraphics[width=\textwidth]{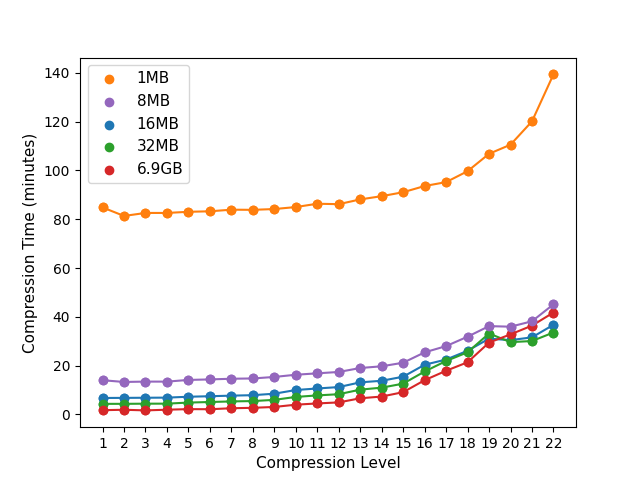}
    \subcaption{Compression Level for variation in Compression Time}
    \label{ubuntuwct}
\end{subfigure}
\hfill
\begin{subfigure}{0.24\textwidth}
    \includegraphics[width=\textwidth]{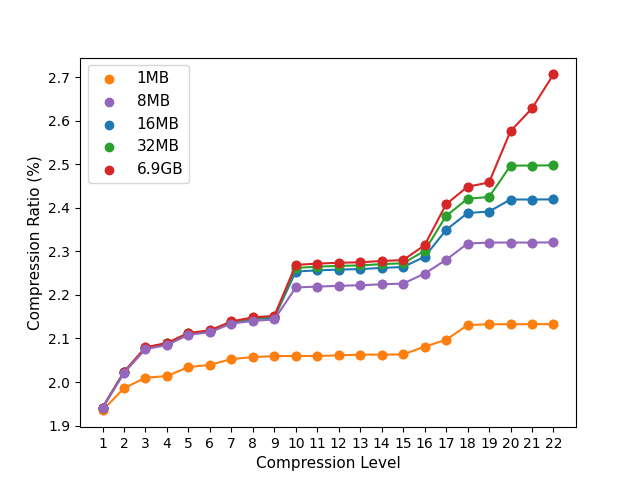}
    \subcaption{Compression Level for variation in Compression Ratio}
    \label{ubuntuwcr}
\end{subfigure}

% \vspace{0.25cm}

% Second Row
\begin{subfigure}{0.24\textwidth}
    \includegraphics[width=\textwidth]{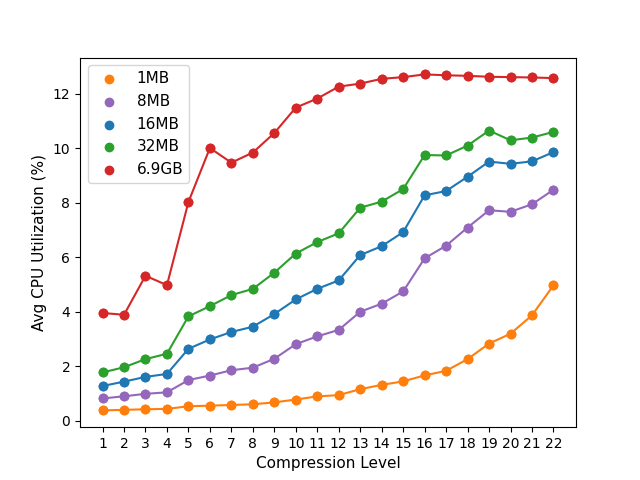}
    \subcaption{Compression Level for variation in avg CPU Utilization}
    \label{ubuntuwcpu}
\end{subfigure}
\hfill
\begin{subfigure}{0.24\textwidth}
    \includegraphics[width=\textwidth]{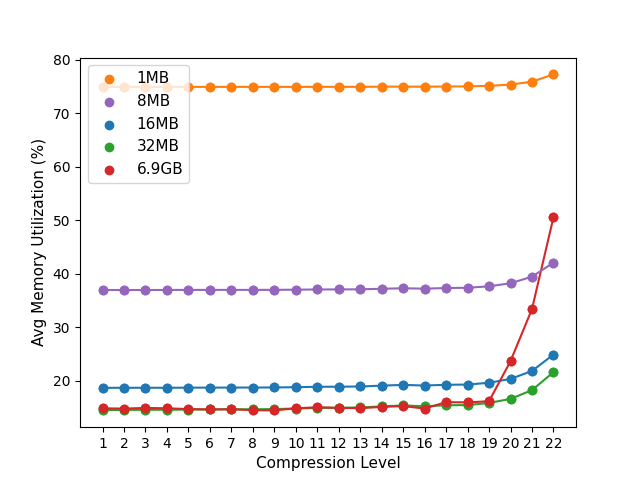}
    \subcaption{Compression Level for variation in avg Memory Utilization}
    \label{ubuntuwmemory}
\end{subfigure}

\caption{Compression Time, Compression Ratio, average CPU Utilization, and average Memory Utilization for variation in Compression Level for a large OS with user data.}
\label{eval:UbuntuW}
\end{figure}

The 1MB chunk size exhibits the highest memory utilization ($\sim$74.89\%), indicating frequent memory allocations without significant fluctuations. The 8MB chunk size demonstrates moderate memory usage ($\sim$36.92\%), maintaining a stable pattern across compression levels. The 16MB chunk size exhibits lower memory utilization ($\sim$18.63\%) while maintaining stability. The 32MB chunk size further reduces memory usage ($\sim$14.48\%) with no sudden variations. The whole chunk size shows the lowest memory utilization ($\sim$14.80\%), remaining relatively consistent between compression levels, as shown in Figure~\ref{ubuntuwmemory}.

\begin{figure}[h!]
\centering

% First Row
\begin{subfigure}{0.24\textwidth}
    \includegraphics[width=\textwidth]{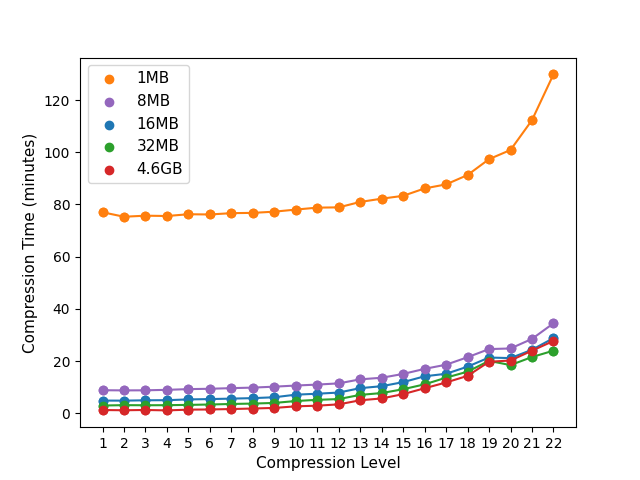}
    \subcaption{Compression Level for variation in Compression Time}
    \label{centwct}
\end{subfigure}
\hfill
\begin{subfigure}{0.24\textwidth}
    \includegraphics[width=\textwidth]{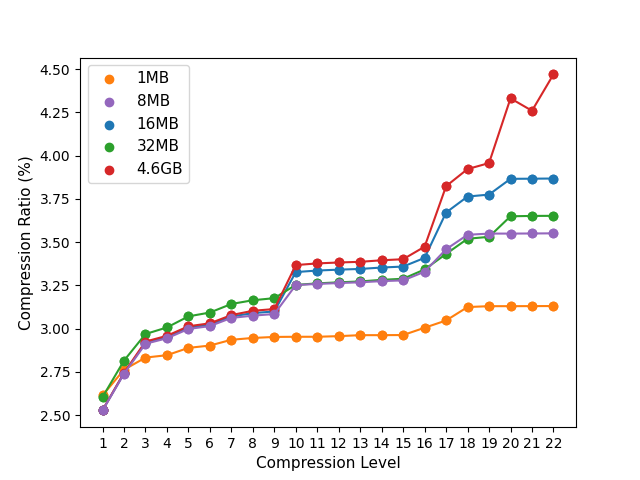}
    \subcaption{Compression Level for variation in Compression Ratio}
    \label{centwcr}
\end{subfigure}

% \vspace{0.25cm}

% Second Row
\begin{subfigure}{0.24\textwidth}
    \includegraphics[width=\textwidth]{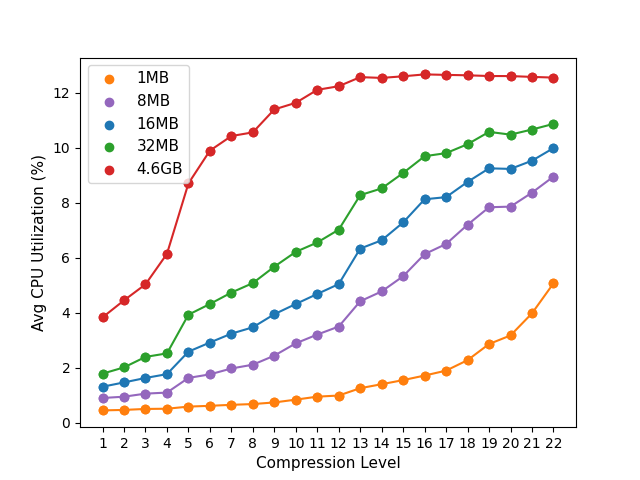}
    \subcaption{Compression Level for variation in avg CPU Utilization}
    \label{centwcpu}
\end{subfigure}
\hfill
\begin{subfigure}{0.24\textwidth}
    \includegraphics[width=\textwidth]{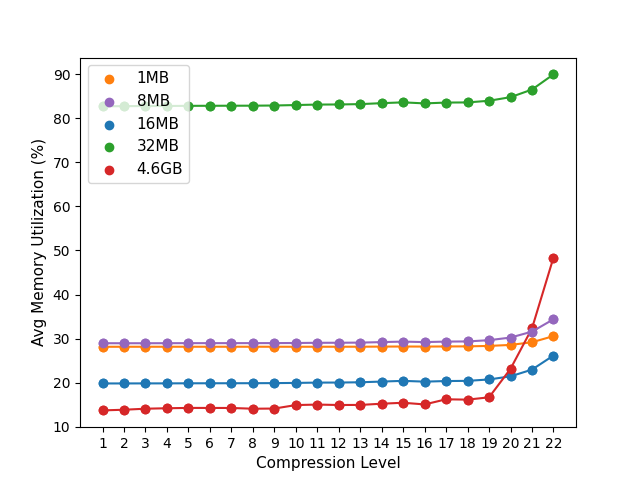}
    \subcaption{Compression Level for variation in avg Memory Utilization}
    \label{centwmemory}
\end{subfigure}

\caption{Compression Time, Compression Ratio, average CPU Utilization, and average Memory Utilization for variation in Compression Level for a medium OS with user data.}
\label{eval:CentW}
\end{figure}

\begin{figure}[h!]
\centering
% First Row
\begin{subfigure}{0.24\textwidth}
    \includegraphics[width=\textwidth]{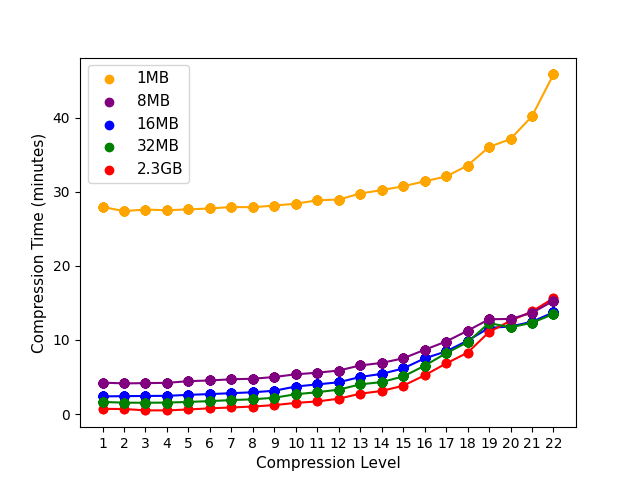}
    \subcaption{Compression Level for variation in Compression Time}
    \label{dslwct}
\end{subfigure}
\hfill
\begin{subfigure}{0.24\textwidth}
    \includegraphics[width=\textwidth]{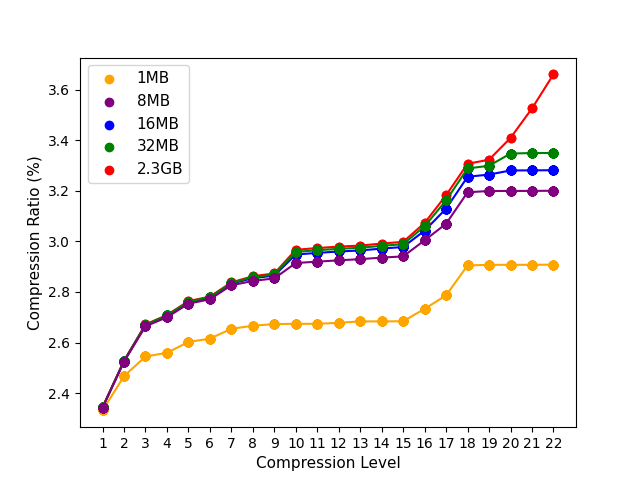}
    \subcaption{Compression Level for variation in Compression Ratio}
    \label{dslwcr}
\end{subfigure}
% \vspace{0.25cm}
% Second Row
\begin{subfigure}{0.24\textwidth}
    \includegraphics[width=\textwidth]{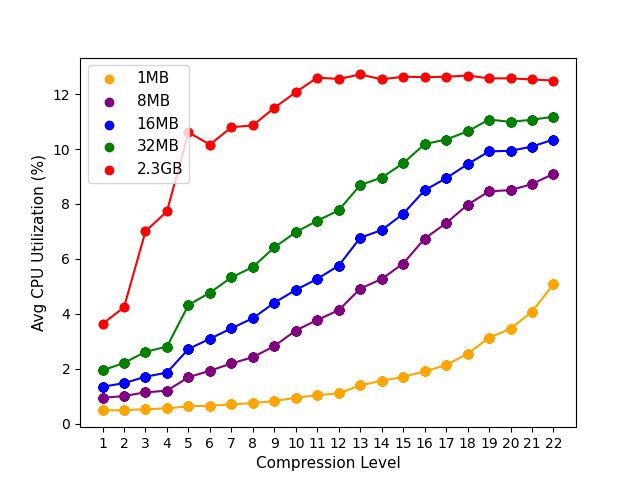}
    \subcaption{Compression Level for variation in avg CPU Utilization}
    \label{dslwcpu}
\end{subfigure}
\hfill
\begin{subfigure}{0.24\textwidth}
    \includegraphics[width=\textwidth]{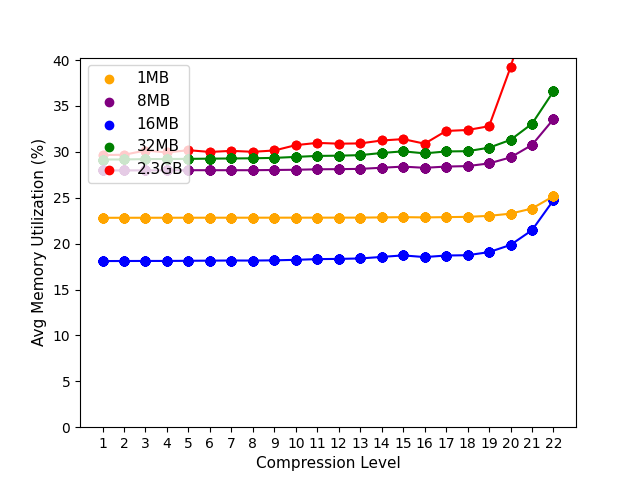}
    \subcaption{Compression Level for variation in avg Memory Utilization}
    \label{dslwmemory}
\end{subfigure}

\caption{Compression Time, Compression Ratio, average CPU Utilization, and average Memory Utilization for variation in Compression Level for a small OS with user data.}
\label{eval:DSLW}
\end{figure}

\begin{table*}[h]
\centering
\resizebox{\textwidth}{!}{
\begin{tabular}{|c|c|c|c|c|c|c|c|}
\hline
\textbf{OS Size} & \textbf{User Data} & \textbf{Chunk Size} & \textbf{Compression Time} & \textbf{Compression Ratio} & \textbf{CPU Usage} & \textbf{Memory Usage} & \textbf{Recommendation} \\
\hline
\multirow{10}{*}{Large} & \multirow{5}{*}{Without} 
& 1MB  & Very High & Very Low  & Very Low  & High        & Not recommended \\
& & 8MB  & High      & Low       & Low       & Moderate    & Not recommended \\
& & \cellcolor{green!20}16MB & \cellcolor{green!20}Moderate & \cellcolor{green!20}Moderate & \cellcolor{green!20}Moderate & \cellcolor{green!20}Low  & \cellcolor{green!20}Balanced \\
& & 32MB & Low       & High      & High      & Very High   & Good but high usage \\
& & Whole Chunk & Very Low & High & Very High & Varies & Good but high usage\\
\cline{2-8}
& \multirow{5}{*}{With} 
& 1MB  & Very High & Very Low  & Very Low  & Very High   & Not recommended \\
& & 8MB  & High      & Low       & Low       & High        & Not recommended \\
& & \cellcolor{green!20}16MB & \cellcolor{green!20}Moderate & \cellcolor{green!20}Moderate & \cellcolor{green!20}Moderate & \cellcolor{green!20}Moderate  & \cellcolor{green!20}Balanced \\
& & 32MB & Low       & High      & High      & Low         & Good but high usage \\
& & Whole Chunk & Very Low & High & Very High & Varies & Good but high usage\\
\hline
\multirow{10}{*}{Medium} & \multirow{5}{*}{Without}
& 1MB  & Very High & Very Low  & Very Low  & Moderate    & Not recommended \\
& & 8MB  & High      & Low       & Low       & High        & Not recommended \\
& & \cellcolor{green!20}16MB & \cellcolor{green!20}Moderate & \cellcolor{green!20}Moderate & \cellcolor{green!20}Moderate & \cellcolor{green!20}Low  & \cellcolor{green!20}Balanced \\
& & 32MB & Low       & High      & High      & Very Low    & Good but high usage \\
& & Whole Chunk & Very Low & High & Very High & Varies & Good but high usage\\
\cline{2-8}
& \multirow{5}{*}{With}
& 1MB  & Very High & Very Low  & Very Low  & Moderate    & Not recommended \\
& & 8MB  & High      & Low       & Low       & High        & Not recommended \\
& & \cellcolor{green!20}16MB & \cellcolor{green!20}Moderate & \cellcolor{green!20}Moderate & \cellcolor{green!20}Moderate & \cellcolor{green!20}Low  & \cellcolor{green!20}Balanced \\
& & 32MB & Low       & High      & High      & Very High   & Good but high usage \\
& & Whole Chunk & Very Low & High & Very High & Varies & Good but high usage\\
\hline
\multirow{10}{*}{Small} & \multirow{5}{*}{Without}
& 1MB  & Very High & Very Low  & Very Low  & Low         & Not recommended \\
& & 8MB  & High      & Low       & Low       & Moderate    & Not recommended \\
& & \cellcolor{green!20}16MB & \cellcolor{green!20}Moderate & \cellcolor{green!20}Moderate & \cellcolor{green!20}Moderate & \cellcolor{green!20}Very Low  & \cellcolor{green!20}Balanced \\
& & 32MB & Low       & High      & High      & High        & Good but high usage \\
& & Whole Chunk & Very Low & High & Very High & Varies  & Good but high usage\\
\cline{2-8}
& \multirow{5}{*}{With}
& 1MB  & Very High & Very Low  & Very Low  & Low         & Not recommended \\
& & 8MB  & High      & Low       & Low       & Moderate    & Not recommended \\
& & \cellcolor{green!20}16MB & \cellcolor{green!20}Moderate & \cellcolor{green!20}Moderate & \cellcolor{green!20}Moderate & \cellcolor{green!20}Very Low  & \cellcolor{green!20}Balanced \\
& & 32MB & Low       & High      & High      & High        & Good but high usage \\
& & Whole Chunk & Very Low & High & Very High & Varies  & Good but high usage\\
\hline
\end{tabular}
}
\vspace{0.7em}
\caption{Summary of observations for large, medium, and small OSes with and without user data with varying chunk sizes and recommendations}
\label{tab:os_with_and_without_userdata}
\end{table*}

\subsection{Medium OS of Size 4.6GB} 
\subsubsection{Compression Time}
 
The 1MB chunk size takes the longest time (ranging from $\sim$77.01 minutes to $\sim$129.82 minutes), depending on the compression level, for compression, as shown in Figure~\ref{centwct}, where the orange line is significantly higher than the others. Larger chunks, such as 32MB and the whole chunk, reduce the compression time to $\sim$2.97 minutes and $\sim$1.24 minutes, respectively.
This indicates that compression time decreases significantly with increasing chunk size. Larger chunks allow better resource utilization, reducing overhead and increasing processing speed.
As compression levels increase, the time required also increases, especially for smaller chunks, where the jump becomes sharp after level 15. Larger chunks exhibit a more gradual increase,as shown in Figure~\ref{centwct}. This suggests that while higher compression levels improve compression ratios, they introduce additional computational overhead, especially for smaller chunks.
    
    \subsubsection{Compression Ratio}  
    As the compression level increases, the compression ratio improves for all chunk sizes as shown in Figure~\ref{centwcr}. Beyond Level 15, there is a sharper increase in the compression ratio, particularly for larger chunk sizes. 1MB chunk size has the lowest compression ratio ($\sim$2.61{\%}), while 8MB, 16MB, and 32MB chunk sizes achieve compression ratios of $\sim$3.55{\%} to 3.65{\%} at higher levels. In contrast, whole chunk size achieves the highest compression ratio ($\sim$4.46{\%} at Level 22). 
    \subsubsection{CPU Utilization} 
    CPU usage increases with compression level for all chunk sizes. The 1MB chunk size has the lowest CPU utilization ($\sim$0.45-5.02{\%}), remaining stable across levels. The 8MB, 16MB, and 32MB chunk sizes show a gradual increase in CPU utilization ($\sim$0.98-10.86{\%}) as compression levels increase. The whole chunk size experiences a sharp increase in CPU usage beyond level 5, reaching a peak of $\sim$12.55{\%} CPU utilization, indicating a high computational load, as shown in  Figure~\ref{centwcpu}.    
    \subsubsection{Memory Utilization}
    The 1MB chunk size exhibits relatively stable memory utilization ($\sim$28.14{\%}), indicating frequent memory allocations without sudden spikes. The 8MB and 16MB chunk sizes maintain slightly higher memory usage ($\sim$28.95 {\%} and 19.82{\%}), remaining stable across compression levels. The 32MB chunk size shows consistently higher memory utilization ($\sim$82.72{\%}), increasing at higher compression levels. The whole chunk size shows a sudden increase in memory usage beyond compression level 18, peaking at $\sim$48.37{\%} utilization, suggesting increased memory demands at higher compression levels, as shown in Figure~\ref{centwmemory}.

\subsection{Small OS of Size 2.3GB}
 \subsubsection{Compression Time}  
 % Compression time decreases significantly with increasing chunk size.
 The 1MB chunk size takes the longest time ($\sim$28.15 minutes), as shown in Figure~\ref{dslwct}, but this is due to significantly lower compression efficiency. Larger chunks, such as 32MB and the whole chunk, reduce the compression time to $\sim$2.08 minutes and $\sim$1.32 minutes, respectively. This indicates that compression time decreases significantly with increasing chunk size.

        \subsubsection{Compression Ratio} 
        The 1MB Chunk Size has the lowest compression ratio ($\sim$3.03{\%}) at higher levels. The 8MB, 16MB, and 32MB chunk sizes achieve compression ratios of $\sim$3.33{\%} to 3.5{\%} at higher levels, while the whole chunk size achieves the highest compression ratio (~3.67{\%} at Level 22) as shown in Figure~\ref{dslwcr}.
        \subsubsection{CPU Utilization} CPU usage increases with chunk size. The 1MB chunk size has the lowest CPU utilization ($\sim$0.43{\%}). The 8MB, 16MB, and 32MB chunks see a gradual increase in CPU utilization ($\sim$0.97{\%}, 1.36{\%}, and 1.84{\%} respectively). The whole chunk shows the highest CPU utilization ($\sim$3.96{\%}), indicating a heavy computational load as shown in Figure~\ref{dslwcpu}.
        \subsubsection{Memory Utilization} The 1MB chunk size exhibits the highest memory utilization ($\sim$74.68{\%}), likely due to frequent memory allocations. The 8MB and 16MB chunk sizes show slightly higher memory usage ($\sim$77.99{\%} and $\sim$77.83{\%}, respectively). The 32MB chunk has significantly lower memory usage ($\sim$15.42{\%}). The whole chunk utilizes around 32.75{\%} memory, which is expected due to more efficient memory handling for large data, as shown in Figure~\ref{dslwmemory}.

\section{Discussion}
\subsection{Trends Cutting Across All Combinations}
An analysis of OS of large, medium, and small sizes highlights key trends governing compression efficiency across different sizes of OS, chunk sizes, and absence/presence of user data, refer to Table~\ref{tab:os_with_and_without_userdata}. Larger chunks (e.g., 32MB or whole chunk) consistently achieve higher compression ratios and significantly faster processing times across all sizes of OS. However, they require higher memory and CPU usage, especially in a large OS. While adding user data generally increases compression ratios, it comes with increased compression time, CPU, and memory overhead. The impact is more severe in large OS and is especially pronounced for smaller chunk sizes.

Here are the optimal chunk sizes.

\begin{itemize}[label=\textbullet]
\item \textit{Worst case} 1MB chunks consistently perform poorly, offering low compression ratios and the longest processing times across all configurations.
\item \textit{Best for compression} Larger chunks with higher compression levels (20–22) yield the best compression ratios, but with high CPU and memory usage.
\item \textit{Best for speed} A whole chunk or a 32MB chunk minimizes time with an acceptable compression ratio, but with high CPU and memory usage.
\item \textit{Balanced} 16MB chunks with compression levels 10–15 offer the best trade-offs between ratio, time, and resource usage.
\end{itemize}

\subsection{OS-specific Observations}
\noindent \textbf{Small OS}  
Without user data, Whole chunk compression achieves the highest efficiency but significantly higher resource costs. 16MB chunks provide the best balance between compression ratio, CPU, and memory usage. With user data, the compression ratio slightly improves, memory and CPU demands rise significantly, making 16MB chunks with levels 10–15 the most practical choice.\\
\textbf{Medium OS}  
16MB chunks offer the best trade-off between compression time, memory usage, and compression ratio for both with and without user data. Larger chunks (i.e., 32MB and whole chunks) are acceptable but not ideal due to slightly higher memory demands.\\
\textbf{Large OS}  
16MB chunks are the recommended setting, balancing efficiency and compression time for both with and without user data. 32MB chunks are acceptable if slightly higher compression is needed at the cost of increased memory.

\subsection{Recommendations}
\begin{comment}The following recommendations provide a practical compression strategy that is adaptable to diverse system architectures and operational constraints, enabling intelligent selection of chunk sizes and levels to meet specific performance or efficiency targets.
\end{comment}
\noindent The following recommendations offer a practical compression strategy that is adaptable to different systems and constraints.
\begin{itemize}[label=\textbullet]
    \item For maximum compression efficiency, use larger chunks with compression levels 20–22.
    \item For balanced performance across time, memory, and compression ratio, 16MB or 32MB chunks with levels 10–15 perform reliably well on all sizes of OS.
    \item For resource-constrained environments, 16MB chunks strike a good balance, especially with user data.
    \item Avoid 1MB chunks universally; they consistently result in the lowest compression efficiency and the longest processing times.
\end{itemize}

%% file: conclusion.tex
\section{Conclusion}
\label{sec:conclusion}
We examine the impact of data chunk size and compression level on compression time, compression ratio, CPU utilization, and memory usage across three different sizes of operating systems, with and without user data. Smaller chunks (e.g., 1MB) consistently deliver lower compression ratios and longer processing times, making them inefficient across all configurations. When speed is the priority, larger chunks, such as 32MB or a whole chunk, are preferable. % over compression efficiency. 
These chunk sizes provide faster processing times, but with a higher CPU and memory overhead. %but sacrifice some compression efficiency.
The use of a moderate chunk size (i.e. 16MB) is recommended for systems with limited memory or CPU resources, as it offers a balance between compression performance and system load. The presence of user data adds to memory usage and processing time, particularly for smaller chunk sizes. In scenarios with user data, larger chunks (e.g. whole chunk) can reduce CPU and memory overhead while maintaining good compression efficiency. 

Compression levels between 10-15 provide a good balance between compression efficiency and processing time for 16MB chunks. This provides a reasonable trade-off between time and resources. It is suitable for general-purpose applications.
\begin{comment}
Moreover, selecting the appropriate compression level requires a careful trade-off between resource utilization and compression efficiency. Lower compression levels (1-3) exhibit minimal computational overhead, making them suitable for scenarios where speed and low resource consumption are prioritized, although they result in lower compression ratios. On the other hand, the highest compression level (23) offers maximum data reduction but demands significantly more computational resources, including processing time, CPU load, and memory usage. 
\end{comment} 
In conclusion, the optimal selection of chunk size and compression level  on what the application needs- speed, compression ratio, CPU utilization, or memory usage. These can be further optimized for different system capabilities by dynamically adjusting the parameters with real-time system performance and user data characteristics.

%Future work could explore dynamic adjustments of these parameters based on real-time system performance and user data characteristics, enabling further refinement of compression strategies to suit varying system capabilities.